\documentclass[
    reprint,twocolumn,
    aps,prb,10pt,amsmath,amssymb,
    longbibliography,superscriptaddress,
    showpacs,preprintnumbers,
    nofootinbib,
]{revtex4-2}

\usepackage{xr-hyper}
\usepackage[colorlinks=true, linkcolor=blue, citecolor=blue, urlcolor=blue, filecolor=blue]{hyperref}
\usepackage{bm,bbm,bbold}
\usepackage{braket, physics}
\usepackage{mathtools}
\usepackage{amsmath,amssymb, amsfonts}
\usepackage[dvipsnames]{xcolor}
\usepackage{graphicx}
\usepackage[section]{placeins}
\usepackage{multirow}
\usepackage{orcidlink}
\usepackage[normalem]{ulem}  
\usepackage{xspace}
\usepackage{dcolumn}
\usepackage{siunitx}
\usepackage{comment}

\begin{document}

\title{Non-Equilibrium phonon transport across diamond heterostructure interfaces}

\author{Jinchen Han}
\affiliation{Department of Mechanical Engineering and Materials Science, University of Pittsburgh, Pittsburgh, PA 15261}

\author{Sangyeop Lee}
\email{sylee@pitt.edu}
\affiliation{Department of Mechanical Engineering and Materials Science, University of Pittsburgh, Pittsburgh, PA 15261}

\begin{abstract}

Diamond is increasingly integrated into electronic devices as a heat spreader owing to its ultrahigh thermal conductivity, yet the contribution of non-equilibrium phonons near diamond interfaces to the interfacial thermal resistance remains poorly understood, particularly in light of the strong momentum-conserving Normal scattering in diamond. Here, using a kinetic Monte Carlo method, we solve the Peierls--Boltzmann transport equation with the Callaway scattering model for interfaces between diamond and Si, GaN, Al, and Ge. We find that the non-equilibrium thermal resistance accounts for approximately 40--65\% of the total interfacial thermal resistance across the four interfaces. Compared with other interfaces involving cubic insulators and metals, diamond interfaces exhibit some of the largest dimensionless non-equilibrium thermal resistances, arising from the exceptionally high Debye temperature of diamond. Except at the Al--diamond interface, where phonon non-equilibrium in Al relaxes within approximately 20~nm of the interface, this non-equilibrium thermal resistance resides predominantly in the non-diamond lead. Consequently, replacing the Si substrate in Si--Si and GaN--Si structures with a diamond substrate increases the non-equilibrium thermal resistance in the Si and GaN leads by factors of approximately 4 and 3, respectively. Furthermore, the strong interfacial non-equilibrium masks the effect of Normal scattering, such that the Callaway model and the relaxation time approximation yield interfacial thermal resistances that agree to within 10\%. These results highlight interface-induced phonon non-equilibrium as a critical consideration in the thermal management of diamond-integrated devices.\end{abstract}

\maketitle

\section{Introduction}

Diamond (DM) has the highest thermal conductivity of any bulk material, exceeding 2000~W/(m$\cdot$K) at room temperature. Combined with its high electrical resistivity, this makes diamond an attractive heat spreader for devices in which localized heat generation limits power density and reliability. In GaN high-electron-mobility transistors (HEMTs) for radio-frequency and power applications, diamond has been integrated as polycrystalline substrates and top-side heat-spreading layers grown by chemical vapor deposition~\cite{felbingerComparisonGaNHEMTs2007,pomeroyLowThermalResistance2014,tadjerReducedSelfHeatingAlGaN2012}, as well as through epitaxial growth on~\cite{hiramaEpitaxialGrowthAlGaN2012} or room-temperature bonding to~\cite{Cheng2020GaN} single-crystal diamond. For Si-based devices, diamond has been incorporated as the buried insulator of silicon-on-diamond substrates, which reduces the thermal resistance of fully depleted MOSFETs compared with conventional silicon-on-insulator~\cite{aleksovSiliconondiamondAdvancedSilicononinsulator2005, mazellierFirstDemonstrationHeat2009}, and more recently as a back-end-of-line-compatible heat-spreading layer for three-dimensional integrated circuits~\cite{malakoutianCoolingFutureSystemonchips2023}.

The benefit of diamond integration, however, is often limited by the thermal resistance at the interface between diamond and the device material. In GaN-on-diamond transistors, the GaN/diamond interface is the largest contributor to the device thermal resistance~\cite{pomeroyLowThermalResistance2014}. This interfacial thermal resistance originates from (i) imperfect bonding, such as interlayers, voids, and roughness, and (ii) the intrinsic phonon spectral mismatch that limits cross-interface transmission. The former has been substantially reduced by interfacial engineering, such as optimizing bonding processes and interlayers~\cite{Gu2021, Cheng2020GaN, sunReducingGaNondiamondInterfacial2015, malakoutianLosslessPhononTransition2025}. As interfacial engineering pushes the resistance toward the limit set by phonon spectral mismatch, the intrinsic contribution becomes increasingly important. The high Debye temperature of diamond leads to a strong phonon spectral mismatch with most materials, which restricts elastic phonon transmission across the interface.

The intrinsic interfacial thermal resistance is commonly estimated by the Landauer formalism combined with interfacial scattering models such as diffuse mismatch model and radiation limit, which assumes that phonons in each lead are in local equilibrium~\cite{swartzThermalBoundaryResistance1989}. Near an interface, however, phonon--interface scattering drives the phonon distribution away from equilibrium. The relaxation of this non-equilibrium through intrinsic scattering generates additional thermal resistance in the near-interface regions of both leads~\cite{Han2024PRM,Li2023,Han2025, Han2024APL}. At metal--nonmetal interfaces, the non-equilibrium between electrons and phonons in the metal contributes a further resistance~\cite{majumdarRoleElectronPhonon2004,Han2025}. Our previous study showed that this non-equilibrium thermal resistance increases with the Debye temperature ratio of the paired cubic III-V semiconductors~\cite{Han2024PRM}. Given the exceptionally high Debye temperature of diamond, diamond interfaces are expected to exhibit particularly strong non-equilibrium. Moreover, because the resulting resistance resides within the device material adjacent to the interface, it can directly affect heat removal from hot spots.

Despite this practical relevance, theoretical studies of interfacial thermal transport in diamond-based heterostructures remain limited, partly because capturing the near-interface non-equilibrium in diamond requires solving the Peierls--Boltzmann equation (PBE) with sufficient fidelity. In diamond, phonon--phonon scattering is dominated by momentum-conserving normal (N) scattering rather than umklapp (U) scattering. The widely used relaxation time approximation (RTA) ignores the momentum conserving nature of N-scattering and underestimates the thermal conductivity of diamond by 32\% at room temperature~\cite{Ma2014}. The Callaway model~\cite{Callaway1959} addresses this limitation by relaxing N- and U-scattering toward different local equilibrium distributions, and has been implemented in numerical solutions of the PBE~\cite{Guo2017,lee_thermal_2019}.

In this work, we study several diamond-based heterostructures to quantify how phonon non-equilibrium and momentum-conserving scattering affect interfacial thermal transport. We incorporate the Callaway model into an established kinetic MC method to solve the PBE for interfaces with semi-infinite leads, pairing Si, GaN, Al, and Ge with diamond. Our results reveal that diamond interfaces exhibit significant phonon non-equilibrium with the largest dimensionless non-equilibrium resistances. The phonon non-equilibrium causes significant increase of local thermal resistivity near the interface in non-diamond lead. Furthermore, the significant non-equilibrium masks the effect of momentum-conserving N-scattering near the interface, such that the RTA and the Callaway model yield nearly identical interfacial thermal resistances.
\section{Method}

We solve the one-dimensional, steady-state PBE with the Callaway scattering model using an MC method:
\begin{equation}
\label{eq:PBE_Callaway}
v_{x,i}\frac{de_{i}^d}{dx} = -\frac{e_{i}^d - e_{i}^{d0}}{\tau_{U,i}} - \frac{e_{i}^d - e_{i}^{d,\mathrm{disp}}}{\tau_{N,i}}.
\end{equation}
where $e_{i}^d$ is the deviational energy distribution of mode $i$, defined as $\hbar\omega_i(f_i-f_i^0(T_{\mathrm{ref}}))$, and $e_i^{d0}=\hbar\omega_i(f_i^0(T)-f_i^0(T_{\mathrm{ref}}))$ is its local-equilibrium counterpart. Here, $\hbar$ is the Planck constant, $\omega_i$ is the phonon frequency, $f_i$ is the phonon distribution function, $f_i^0$ is the Bose--Einstein distribution, $T$ is the local temperature, and $T_{\mathrm{ref}}$ is a reference temperature. In Eq.~\ref{eq:PBE_Callaway}, $v_{x,i}$ is the group velocity along $x$, and $\tau_{U,i}^{-1}$ and $\tau_{N,i}^{-1}$ are the U- and N-scattering rates, respectively. Similarly, $e_{i}^{d,\mathrm{disp}}=\hbar\omega_i(f_i^{\mathrm{disp}}-f_i^0(T_{\mathrm{ref}}))$, where $f_i^{\mathrm{disp}}$ is the displaced Bose--Einstein distribution, which is the equilibrium distribution under N-scattering and is expressed as
\begin{equation}
f_{i}^{\mathrm{disp}} = \left[\exp\!\left(\frac{\hbar(\omega_{i} - q_{x,i} u_{x})}{k_{B}T}\right) - 1\right]^{-1}.
\label{eq:displaced_BE}
\end{equation}
where $k_{B}$ is the Boltzmann constant and $q_{x,i}$ is the $x$-component of the wavevector. The phonon drift velocity along $x$, $u_{x}$, is a macroscopic quantity common to all modes and is determined by enforcing momentum conservation in N-scattering~\cite{Callaway1959},
\begin{equation}
\sum_{i}\frac{q_{x,i}(f_{i} - f_{i}^{\mathrm{disp}})}{\tau_{N,i}} = 0. 
\label{eq:momentum_conservation}
\end{equation}
Assuming a small deviation from equilibrium, we linearize $f_{i}^{\mathrm{disp}}$ about $u_{x}=0$ as
\begin{equation}
f_{i}^{\mathrm{disp}} \approx f_{i}^{0} + f_{i}^{0}\left(f_{i}^{0} + 1\right)\frac{\hbar q_{x,i} u_{x}}{k_{B}T},
\label{eq:linearized_fdisp}
\end{equation}
Here, the stationary Bose-Einstein distribution $f_i^0$ is evaluated at $T_{\mathrm{ref}}=$300 K.
Equation~\ref{eq:momentum_conservation} then reduces to a linear equation in $u_x$ that can be solved directly.

The simulation domain contains a single interface between two semi-infinite leads. The leads are truncated at a finite length, and self-consistent boundary conditions are applied at the truncated ends to enforce the phonon distribution of an infinitely long sample~\cite{Li2023}. This bulk distribution, $e_i^{d,\mathrm{bulk}}$, is obtained from Eq.~\ref{eq:PBE_Callaway} by assuming a uniform temperature gradient and approximating $de_i^d/dx \approx de_i^{d0}/dx$. Based on $e_i^{d,\mathrm{bulk}}$, the thermal energy emission rates per unit area from the hot and cold boundaries, which emit phonons propagating along the $+x$ and $-x$ directions (denoted as modes $i^+$ and $i^-$), respectively, are
\begin{equation}
\begin{split}
\dot{\varepsilon}_{H} = \frac{1}{V_{\mathrm{uc}}N}&\sum_{\substack{i^+}} v_{x,i^+}\frac{de_{i^+}^{0}}{dT} \bigg[ (T_{H} - T_{\mathrm{ref}}) \\&- \tau_{\mathrm{ph},i^+}\,v_{x,i^+}\frac{dT}{dx} + T_{H}\frac{\tau_{\mathrm{ph},i^+}}{\tau_{N,i^+}}\frac{q_{x,i^+}u_{x}}{\omega_{i^+}} \bigg],
\label{eq:emission_rate+}
\end{split}
\end{equation}
\begin{equation}
\begin{split}
\dot{\varepsilon}_{C} = \frac{1}{V_{\mathrm{uc}}N}&\sum_{\substack{i^-}} v_{x,i^-}\frac{de_{i^-}^{0}}{dT} \bigg[ (T_{C} - T_{\mathrm{ref}}) \\&- \tau_{\mathrm{ph},i^-}\,v_{x,i^-}\frac{dT}{dx} + T_{C}\frac{\tau_{\mathrm{ph},i^-}}{\tau_{N,i^-}}\frac{q_{x,i^-}u_{x}}{\omega_{i^-}} \bigg],
\label{eq:emission_rate-}
\end{split}
\end{equation}
where $\tau_{\mathrm{ph},i}$ is the total relaxation time given by $\tau_{\mathrm{ph},i}^{-1}=\tau_{N,i}^{-1}+\tau_{U,i}^{-1}$, $V_{\mathrm{uc}}$ is the unit-cell volume, and $N$ is the number of wavevectors sampled in the Brillouin zone. The hot- and cold-boundary temperatures, $T_{H}$ and $T_{C}$, are fixed, whereas the temperature gradient $dT/dx$ at each boundary is updated iteratively until it matches the gradient obtained from the PBE solution. When N-scattering is negligible, the $u_{x}$ terms in Eqs.~\ref{eq:emission_rate+} and~\ref{eq:emission_rate-} vanish, and the boundary conditions reduce to the standard form under the relaxation time approximation (RTA).

We assume that the interfaces are free of strain, so that interface-induced scattering occurs only at the interface itself. Interface-phonon scattering at the four diamond-based interfaces, Si-DM, GaN-DM, Al-DM, and Ge-DM, is modeled using the diffuse mismatch model (DMM). Inelastic interfacial scattering is not considered because, to the best of our knowledge, there is no clear experimental evidence that it is significant at these interfaces at room temperature.

The MC method used in this work is similar to that in our previous studies, which solved the PBE under the RTA~\cite{Han2024PRM,Han2024APL,Li2023,Han2025}, except that we use the Callaway scattering model to capture the momentum-conserving nature of N-scattering. We therefore focus here on how this momentum conservation is simulated; all other details can be found in our previous work~\cite{Han2024PRM,Han2024APL,Li2023,Han2025}.

Each sampling particle carries a deviational energy of either $+\epsilon$ or $-\epsilon$, where $\epsilon$ is the same for all modes, and the particles undergo advection and scattering operations. Whereas each particle was simulated independently in our previous studies~\cite{Han2024PRM,Han2024APL,Li2023,Han2025}, here all particles are simulated simultaneously to enforce total momentum conservation along $x$ upon N-scattering and thereby capture the resulting collective motion of phonons.

When a particle is selected for scattering with the probability of $1-\exp(-\Delta t/\tau_{\mathrm{ph},i})$ where $\Delta t$ is the physical time interval, it is removed, and a new particle of the same sign is generated in a mode sampled from the distribution function
\begin{equation}
p_j=
\frac{C_j/\tau_{\mathrm{ph},j}}
{\displaystyle\sum_k C_k/\tau_{\mathrm{ph},k}}.
\label{eq:acc_dist_energy}
\end{equation}
Here, $C_j=\hbar\omega_j\left.\partial f_j^0/\partial T\right|_{T_{\mathrm{ref}}}$ is the modal heat capacity. The summation runs over all phonon modes in the material.
Because every sampling particle carries the same quantity of energy regardless of its mode, energy conservation is enforced simply by conserving the net number of particles, i.e., the number of positive particles minus that of negative particles. We then determine the type of the scattering event. 

When a particle in mode $i$ scatters, the event is stochastically determined to be N-type with probability $\tau_{\mathrm{ph},i}/\tau_{N,i}$ and U-type otherwise. For U-scattering, no further step is needed, since the particles generated from Eq.~\ref{eq:acc_dist_energy} follow the stationary Bose--Einstein distribution, which is the equilibrium distribution under U-scattering. For N-scattering, however, momentum conservation requires an additional step, which gives rise to the asymmetric drift term containing $u_x$ in Eq.~\ref{eq:linearized_fdisp}~\cite{lee_thermal_2019}. In each control volume, we tally the net momentum removed with the N-scattered particles and restore it by generating particle pairs. Each pair consists of two particles in counterpart modes that have the same frequency and opposite $q_x$, one with positive and the other with negative group velocity along $x$. To sample the pair, we label the modes with positive group velocity along $x$ as $j=1,2,\ldots,M^+$ and define the cumulative distribution function
\begin{equation}
F\left(i^+\right)=\frac{\sum_{j=1}^{i^+}\omega_{j}f_{j}^0\left(f_{j}^0+1\right)\left|q_{x,j}\right|\tau_{N,j}^{-1}}{\sum_{j=1}^{M^+}\omega_{j}f_{j}^0\left(f_{j}^0+1\right)\left|q_{x,j}\right|\tau_{N,j}^{-1}},
\label{eq:pair_dist}
\end{equation}
where the denominator runs over all modes with positive group velocity, so that $F(0)=0$ and $F(M^+)=1$. A random number $R$ uniformly distributed on $(0,1]$ is drawn, and the mode $i^+$ satisfying $F\left(i^+-1\right)<R\le F\left(i^+\right)$ is selected. The pair then consists of one particle in mode $i^+$ and one in its counterpart $i^-$, which satisfy $q_{x,i^-}=-q_{x,i^+}$ and $\omega_{i^-}=\omega_{i^+}$. The two particles are assigned opposite signs: the particle in mode $i^+$ has sign $s\in\{+1,-1\}$ and that in mode $i^-$ has sign $-s$, where $s$ is chosen to match the direction of the momentum deficit. Because the two particles have equal and opposite deviational energies, the pair adds no net energy and an $x$ component of crystal momentum equal to $2s\epsilon q_{x,i^+}/\omega_{i^+}$. Each pair is placed at a random position within the control volume. Pairs are generated sequentially until the cumulative added momentum exceeds the removed momentum. Because pair generation can cause rapid growth of the particle population, we perform particle cancellation every simulation time step. Each control volume is divided into 100 sub-cells, and any two particles occupying the same mode with opposite sign $s$ within the same sub-cell are removed.

The deviational energy distribution $e^d_i$ in each control volume is obtained simply by counting the particles in each mode within that volume:
\begin{equation}
e_i^d
=
\frac{N V_{\mathrm{uc}}}{\Delta x}
\frac{\dot\varepsilon_H+\dot\varepsilon_C}{N_p}
\sum_p s_p\Delta t_p.
\label{distribution_from_particle}
\end{equation}
Here, $N_p$ is the total number of boundary-emitted particles, and $\Delta x$ is the width of the control volume. The summation includes all sampling particles contributing to mode $i$ within that control volume, with $s_p=\pm1$ denoting the particle sign and $\Delta t_p$ its accumulated residence time in that mode within the control volume.

The local thermophysical properties, such as the temperature and the heat flux $q''$, are computed from $e_i^d$. Since we are primarily interested in the thermal resistance caused by interface-phonon scattering and by the relaxation of non-equilibrium phonons near the interface, we decompose the total thermal resistance, $R_{\mathrm{tot}}=(T_{H}-T_{C})/q''$, into three components: the bulk resistance $R_{b}$, the resistance directly associated with interface-phonon scattering $R_{\mathrm{int}}^{0}$, and the additional resistance arising from interface-induced carrier non-equilibrium $R_{\mathrm{neq}}$. The last component is calculated from the entropy generation rate as
\begin{equation}
R_{\mathrm{neq}}
=
\frac{T_0^2}{(q'')^2}
\int \dot{S}(x)\,dx
-
R_b.
\label{eq:Rneq}
\end{equation}
Here, $\dot{S}(x)$ is the local volumetric entropy generation rate. For phonon--phonon scattering under the Callaway model,
\begin{equation}
\begin{aligned}
\dot{S}
={}&
\frac{1}{T_0^2 N V_{\mathrm{uc}}}
\sum_i
\left(e_i^d-e_i^{d0}\right)
\left(\frac{de_i^0}{dT}\right)^{-1}
\\
&\times
\left[
\frac{e_i^d-e_i^{d0}}{\tau_{U,i}}
+
\frac{e_i^d-e_i^{d,\mathrm{disp}}}{\tau_{N,i}}
\right].
\end{aligned}
\label{eq:entropy}
\end{equation}
Because the local entropy generation rate $\dot{S}(x)$ can be viewed as a variance of the phonon distribution, it is biased by the statistical noise arising from the finite number of sample particles. To remove this bias, we extrapolate $\dot{S}(x)$ to the limit of an infinite number of sample particles, following the procedure described in our previous work~\cite{Han2024PRM,Han2024APL,Li2023,Han2025}. The local thermal resistivity is then obtained as $R'(x) = T_0^2\dot{S}(x)/(q'')^2$.

The inputs to the PBE solver, including the harmonic phonon properties and three-phonon scattering rates, are obtained from first-principles calculations using the VASP~\cite{Kresse1993,Kresse1994,Kresse1996a,Kresse1996b}, Phonopy~\cite{Togo2015}, and ShengBTE~\cite{Li2014ShengBTE} packages. For the cubic GaN, we used the interatomic force constants (IFCs) from the database of almaBTE package to calculate its phonon properties~\cite{Carrete2017}. For the diamond, we perform all \textit{ab initio} calculations using the local density approximation (LDA) for exchange--correlation and the projector augmented-wave (PAW) method~\cite{Blochl1994,Kresse1999}. The primitive cell structure is relaxed until the total energy change between electronic iterations is below $10^{-8}$~eV. The second- and third-order IFCs are obtained using finite differences with a $6\times6\times6$ supercell. The cutoff energy is 600~eV for both relaxation and the IFCs calculation. The reciprocal space for electrons is sampled with a $3\times3\times3$ $k$-mesh for the $6\times6\times6$ supercell. For the third order IFCs, we set the interaction cutoff range to include up to the sixth nearest neighbors. The reciprocal space for phonons is sampled with a $19\times19\times19$ mesh to calculate modal phonon properties. The N- and U-scattering rates are computed with modified ShengBTE code. Only scattering events that conserve momentum in the $x$-direction are classified as N-scattering~\cite{Ding2018}. The electron and phonon properties of Si and Al are from our previous work~\cite{Li2023, Han2025}. Note that we model diamond as a defect-free single crystal. The present results therefore represent the intrinsic limit relevant to single-crystal diamond integrated by epitaxial growth or bonding~\cite{hiramaEpitaxialGrowthAlGaN2012,Cheng2020GaN}.

\section{Results}

\begin{figure}[htbp]
\centering
\includegraphics[width=0.8\linewidth]{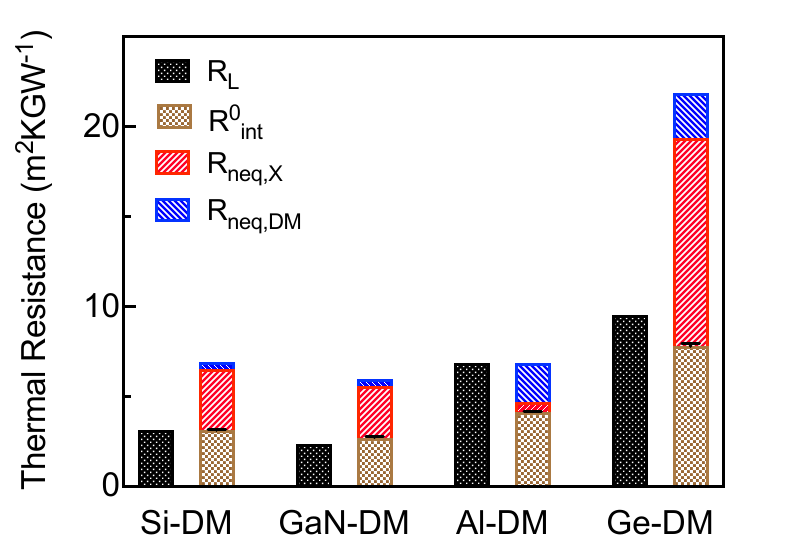}
\caption{Decomposition of the interfacial thermal resistance $R_{\mathrm{int}}$ for the four diamond (DM)-based heterostructures. The stacked bars show the component arising directly from interface-phonon scattering, $R_{\mathrm{int}}^{0}$, and the non-equilibrium contributions from the diamond lead, $R_{\mathrm{neq,DM}}$, and from the non-diamond lead, $R_{\mathrm{neq},X}$ ($X=$ Si, GaN, Al, or Ge). The black bars show the prediction of the Landauer formalism with the diffuse mismatch model, $R_{L}$, for comparison. Error bars on $R_{\mathrm{int}}^{0}$ indicate the statistical uncertainty of the MC simulations.}
\label{fig:decomposition}
\end{figure}

Figure~\ref{fig:decomposition} shows the decomposed interfacial thermal resistance, $R_{\mathrm{int}}$, for the four diamond-based heterostructures and highlights the substantial contribution of the non-equilibrium component, $R_{\mathrm{neq}}$. For the Si--DM and GaN--DM interfaces, where Si and GaN have similar Debye temperatures of about 600~K, the non-equilibrium resistance in the non-diamond lead, $R_{\mathrm{neq},X}$, accounts for approximately 50\% of $R_{\mathrm{int}}$. As a result, $R_{\mathrm{int}}$ substantially exceeds the prediction of the Landauer formalism, $R_{L}$. Expressed as Kapitza lengths, $R_{\mathrm{neq,Si}}$ and $R_{\mathrm{neq,GaN}}$ correspond to 436~nm of Si and 760~nm of GaN, respectively. In contrast, the non-equilibrium resistance in the diamond lead, $R_{\mathrm{neq,DM}}$, is roughly an order of magnitude smaller than $R_{\mathrm{neq},X}$ in both heterostructures. This is because, when interface-phonon scattering is elastic, phonon non-equilibrium near the interface is much more pronounced in the lead with the lower Debye temperature~\cite{Li2023}. Nevertheless, owing to the ultrahigh thermal conductivity of diamond, $R_{\mathrm{neq,DM}}$ corresponds to a considerable Kapitza lengths of 1.94~$\mu$m and 1.71~$\mu$m for the Si--DM and GaN--DM heterostructures, respectively. 

For the Al--DM and Ge--DM interfaces, where Al and Ge have similar Debye temperatures of about 400~K, the phonon spectral mismatch with diamond is larger than in the Si--DM and GaN--DM cases. In these high-mismatch cases, $R_{\mathrm{neq,DM}}$ is about an order of magnitude larger than in the Si--DM and GaN--DM heterostructures. Because interface-phonon scattering is elastic, only the diamond phonons with frequencies below the maximum phonon frequency of Al or Ge can be transmitted across the interface. These transmitting modes make up a much smaller portion of the diamond phonon spectrum than in the Si--DM and GaN--DM cases, so phonon non-equilibrium in the diamond lead becomes more pronounced and $R_{\mathrm{neq,DM}}$ increases accordingly. The corresponding Kapitza lengths of $R_{\mathrm{neq,DM}}$ are about 9--11~$\mu$m.

The Al--DM and Ge--DM heterostructures, however, differ markedly in the non-diamond lead. In the Ge--DM heterostructure, $R_{\mathrm{neq,Ge}}$ is the largest component, accounting for more than half of $R_{\mathrm{int}}$, consistent with the stronger non-equilibrium in the lead with the lower Debye temperature~\cite{Li2023}. In the Al--DM heterostructure, by contrast, $R_{\mathrm{neq,DM}}$ is about six times as large as $R_{\mathrm{neq,Al}}$ and thus dominates $R_{\mathrm{neq}}$. The small $R_{\mathrm{neq,Al}}$ results from the very short mean free paths of both electrons and phonons in Al, which allow non-equilibrium near the interface to relax within a short distance.

For the Al--DM heterostructure, $R_{\mathrm{int}}^{0}$ is substantially lower than $R_{L}$, whereas the two agree within about 20\% for the other heterostructures. This discrepancy arises because the actual phonon distribution near the Al--DM interface deviates strongly from the equilibrium distribution assumed in the Landauer formalism. A similar discrepancy was reported for the Au--Si heterostructure~\cite{Han2025}.

\begin{figure}[htbp]
\centering
\includegraphics[width=1.0\columnwidth]{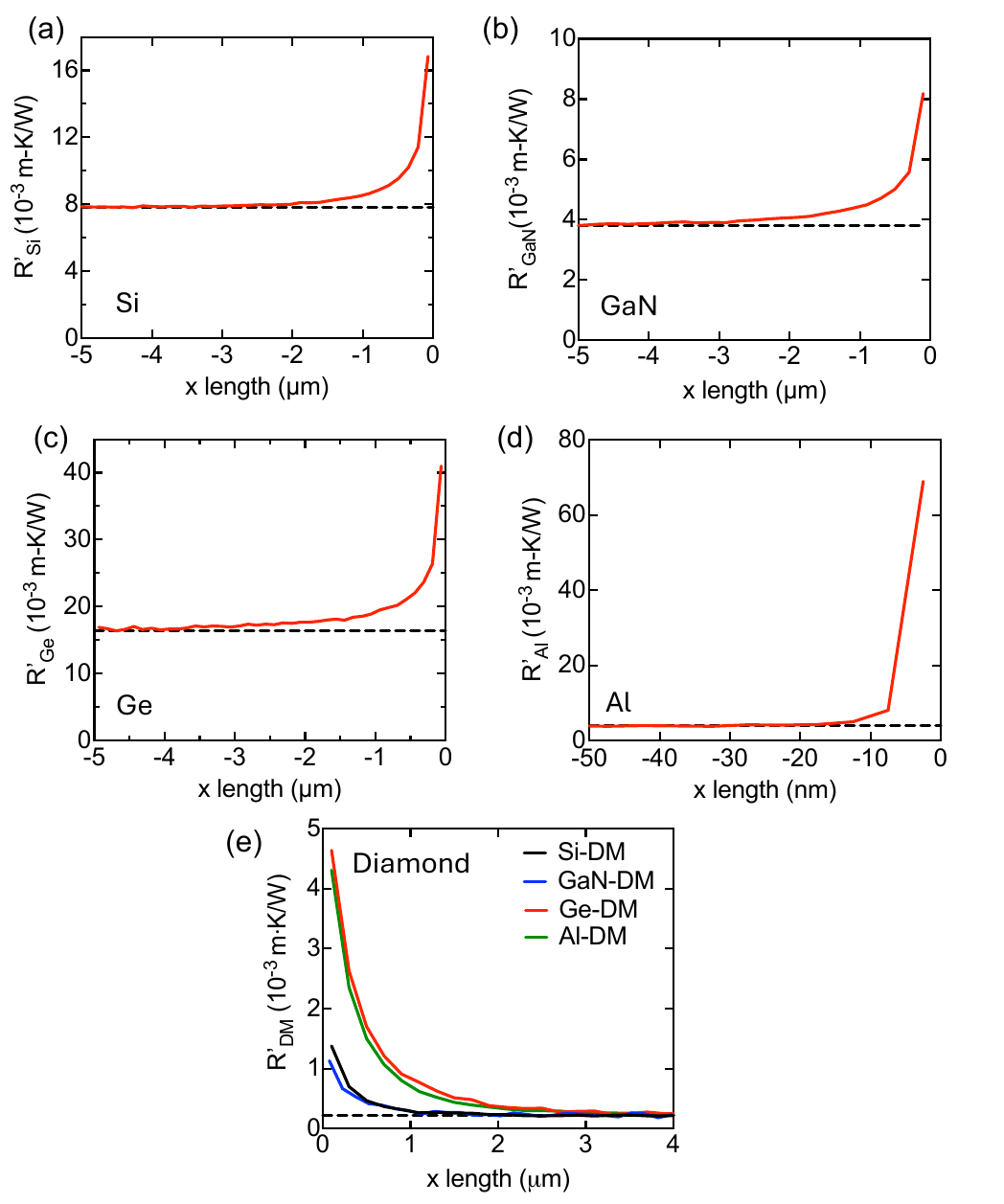}
\caption{Spatial profiles of the local thermal resistivity $R'$ obtained from the MC simulations (solid lines) and the bulk thermal resistivity $R'_{\mathrm{bulk}}$ (dashed lines) in (a) Si, (b) GaN, (c) Ge, and (d) Al, and (e) in diamond for the Si--, GaN--, Ge--, and Al--DM heterostructures. The interface is located at $x = 0$. Note the nanometer length scale in (d).}
\label{fig:rho}
\end{figure}

Figure~\ref{fig:rho} shows the spatial profiles of the local thermal resistivity $R'$ near the interface in all heterostructures, providing further insight into the non-equilibrium resistance breakdown in Fig.~\ref{fig:decomposition}. The deviation of $R'$ from the bulk resistivity, $R'_{\mathrm{neq}} = R' - \kappa_{b}^{-1}$, represents the additional local resistivity arising from carrier non-equilibrium. In all cases, $R'_{\mathrm{neq}}$ peaks at the interface, where interfacial scattering drives the carriers away from their bulk distribution, and vanishes away from the interface as the distribution relaxes back to its bulk form through phonon--phonon scattering (and, in Al, electron--phonon scattering).

On the Si, GaN, and Ge sides [Figs.~\ref{fig:rho}(a)--(c)], the non-equilibrium resistivity is substantial and rises steeply within approximately 500~nm of the interface, where $R'$ reaches more than twice the bulk value. The Ge side exhibits a markedly larger $R'_{\mathrm{neq}}$ than the Si and GaN sides. Its peak value is nearly three and six times those of Si and GaN, respectively. In all three materials, the non-equilibrium induced by interfacial scattering persists over a few micrometers before $R'$ relaxes to the bulk resistivity.

The Al side [Fig.~\ref{fig:rho}(d)] exhibits the highest local resistivity among all cases, with $R'$ adjacent to the interface exceeding the bulk value by more than an order of magnitude, similar to our previous work of Al-Si interface~\cite{Han2025}. This arises from the assumption of an adiabatic interface for electrons. Since electrons cannot transmit through the interface, all thermal energy carried by electrons must be transferred to phonons via electron--phonon scattering in the vicinity of the interface. This large resistivity, however, decays within approximately 20~nm owing to the very short mean free paths of electrons and phonons in Al. The spatial integral of $R'_{\mathrm{neq}}$ therefore remains small, which accounts for the relatively small $R_{\mathrm{neq,Al}}$ in Fig.~\ref{fig:decomposition}.

On the diamond side [Fig.~\ref{fig:rho}(e)], $R'_{\mathrm{neq,DM}}$ is much smaller in absolute magnitude than that on the corresponding X side for the Si--, GaN--, and Ge--DM heterostructures, which accounts for the smaller $R_{\mathrm{neq,DM}}$ compared with $R_{\mathrm{neq,X}}$ in Fig.~\ref{fig:decomposition}. Relative to the bulk resistivity of diamond, however, the non-equilibrium resistivity is considerably larger than on the X side. This is most pronounced when the phonon spectral mismatch is large, as in the Ge--DM and Al--DM cases. The $R'_{\mathrm{neq,DM}}$ adjacent to the interface exceeds $R'_{\mathrm{bulk,DM}}$ by more than an order of magnitude, remains a few times larger up to approximately 1~$\mu$m from the interface, and decays toward zero only over approximately 2~$\mu$m. In contrast, $R'_{\mathrm{neq,DM}}$ for Si--DM and GaN--DM decays within approximately 1~$\mu$m. The slower decay in the Ge--DM and Al--DM heterostructures originates from the considerably lower Debye temperatures, and hence lower maximum phonon frequencies, of Ge and Al compared with those of Si and GaN. Because interface scattering is assumed to be elastic, phonons transmitted into diamond are restricted to frequencies below the maximum phonon frequency of the X side. Heat near the interface in diamond is therefore carried by much lower-frequency phonons in the Ge--DM and Al--DM heterostructures than in the Si--DM and GaN--DM heterostructures. Since these low-frequency phonons have much longer mean free paths in diamond, the non-equilibrium they carry relaxes over a longer distance, resulting in the slower decay of $R'_{\mathrm{neq,DM}}$.

\begin{figure}[htbp]
\centering
\includegraphics[width=0.8\columnwidth]{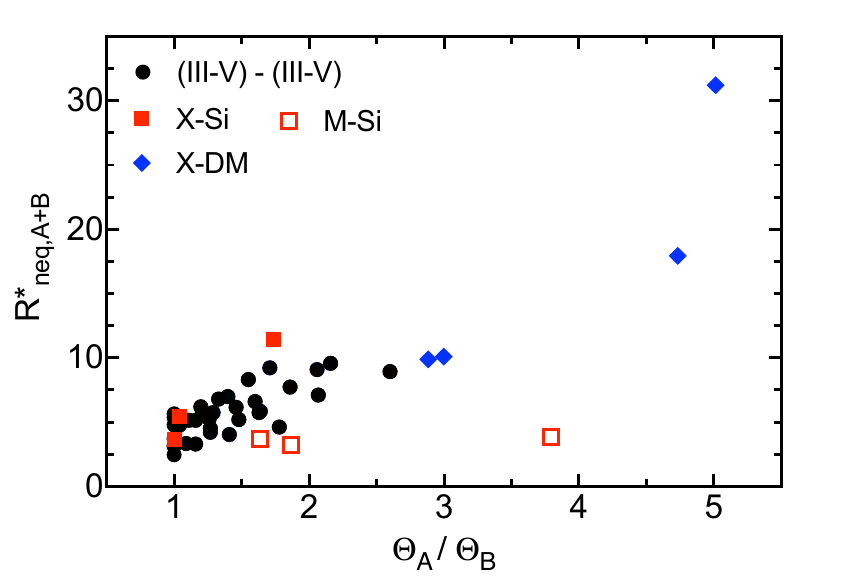}
\caption{Dimensionless non-equilibrium thermal resistance $R_{\mathrm{neq},A+B}^{*}$ as a function of the Debye temperature ratio $\Theta_A/\Theta_B$ ($\Theta_A \geq \Theta_B$). Black circles: interfaces between all pairs of cubic III-V compound semiconductors~\cite{Han2024PRM}. Red solid squares: Si--Si and Ge--Si interfaces~\cite{Li2023} and the GaN--Si interface from this work. Red open squares: metal--Si interfaces with Al, Cu, and Au~\cite{Han2025}. Blue diamonds: X--DM interfaces (X = Si, GaN, Ge, and Al) from this work.}
\label{fig:DebyeTratio}
\end{figure}

To place the non-equilibrium characteristics of diamond interfaces in a broader context, Fig.~\ref{fig:DebyeTratio} compares the dimensionless non-equilibrium thermal resistance of the diamond interfaces with those of III-V and Si-based interfaces~\cite{Han2024PRM,Li2023,Han2025}. Following our previous work~\cite{Han2024PRM}, the non-equilibrium resistance on each side of the interface is normalized by the ballistic resistance of the corresponding material, which removes the influence of different phonon group velocities and specific heats:
\begin{equation}
R_{\mathrm{neq},A+B}^{*} = \frac{R_{\mathrm{neq},A}}{R_{b,A}} + \frac{R_{\mathrm{neq},B}}{R_{b,B}},
\end{equation}
where the ballistic resistance of material X is
\begin{equation}
R_{b,X} = N V_{\mathrm{uc}} \left[ \sum_{i} \left| v_{x,i} \right| \frac{d e_{i}^{0}}{dT} \right]^{-1}.
\end{equation}
Hereafter, $R_{\mathrm{neq},A+B}^{*}$ is denoted $R_{\mathrm{neq}}^{*}$. Consistent with our prior observations for semiconductor interfaces, $R_{\mathrm{neq}}^{*}$ generally increases with the Debye temperature ratio $\Theta_A/\Theta_B$ of the paired materials, and the diamond interfaces extend this trend to considerably larger ratios. In particular, the X--DM interfaces exhibit larger $R_{\mathrm{neq}}^{*}$ than their X--Si counterparts for X = Si, GaN, and Ge, consistent with the greater phonon spectral mismatch arising from the high Debye temperature of diamond. In contrast, $R_{\mathrm{neq}}^{*}$ for the three metal--Si interfaces depends only weakly on the Debye temperature ratio, which may be attributed to the extremely short phonon mean free paths in metals~\cite{Han2025}. Although significant non-equilibrium develops on the metal side near the interface, it decays within tens of nanometers as shown in Fig.~\ref{fig:rho}(d) and therefore does not accumulate into a large resistance. Overall, the DM interfaces span the largest Debye temperature ratios among all interface families considered: Si--DM and GaN--DM exhibit $R_{\mathrm{neq}}^{*}$ comparable to the upper end of the III-V interfaces, whereas Ge--DM and Al--DM exceed all previously studied interfaces by a wide margin. These results indicate that the exceptionally high Debye temperature of diamond drives its interfaces into an extreme non-equilibrium regime.

\begin{figure}[htbp]
\centering
\includegraphics[width=0.8\columnwidth]{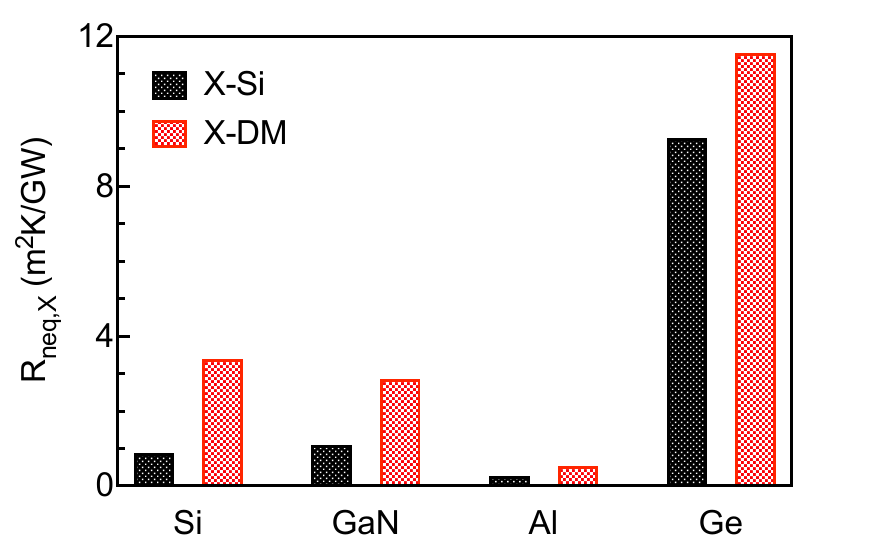}
\caption{Non-equilibrium thermal resistance $R_{\mathrm{neq},\mathrm{X}}$ of lead X (X = Si, GaN, Al, and Ge) in the X--Si (black) and X--DM (red) heterostructures.}
\label{fig:comparison}
\end{figure}

\begin{figure}[htbp]
\centering
\includegraphics[width=1.0\columnwidth]{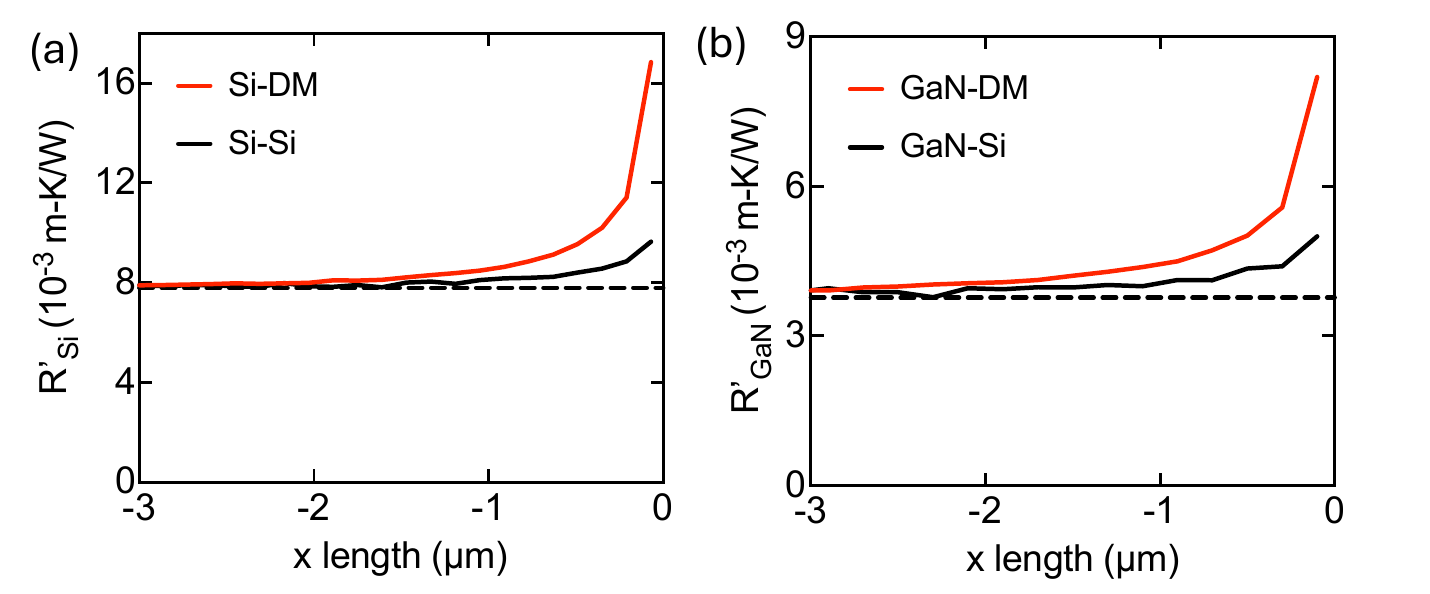}
\caption{Spatial profiles of the local thermal resistivity $R'$ in (a) Si and (b) GaN when paired with diamond (red) and Si (black). The dashed lines indicate the bulk resistivity $\kappa_{b}^{-1}$. The interface is located at $x = 0$.}
\label{fig:DM_Si_rho}
\end{figure}

We further compare the Si-based and DM-based heterostructures to examine how the choice of the opposite lead, Si or DM, affects the thermal resistance of lead X. Figure~\ref{fig:comparison} compares $R_{\mathrm{neq},\mathrm{X}}$ of Si, GaN, Al, and Ge when paired with Si and with DM. In all four cases, $R_{\mathrm{neq},\mathrm{X}}$ is larger when X is paired with DM. The increase is most pronounced for Si and GaN. Replacing the Si lead with DM increases $R_{\mathrm{neq},\mathrm{X}}$ by factors of approximately 4 and 3, respectively. In contrast, the increase for Ge is more modest, since the Ge--Si interface already involves a substantial Debye temperature mismatch.

The local thermal resistivity in Fig.~\ref{fig:DM_Si_rho} reveals where this additional resistance arises. In both Si and GaN, $R'$ is significantly larger when paired with DM than with Si, particularly within approximately 500~nm of the interface. Adjacent to the interface, $R'_{\mathrm{neq}}$ in Si and GaN paired with DM is approximately five and four times as larger, respectively, as when paired with Si. Although diamond is widely employed as a heat spreader for the thermal management of electronics~\cite{felbingerComparisonGaNHEMTs2007,Cheng2020GaN,malakoutianCoolingFutureSystemonchips2023}, its ultrahigh Debye temperature thus substantially increases the local thermal resistivity of the opposite lead near the interface, impeding heat conduction in this region. Since the channel layers of Si and GaN devices can be thinner than 500~nm~\cite{e.popHeatGenerationTransport2006, hickmanHighBreakdownVoltage2019, hickmanFirstRFPower2021}, the entire channel layer, including the hot spot, may lie within this region of elevated resistivity. The diamond-induced increase in the local resistivity of Si and GaN can therefore be a critical issue for thermal management near hot spots.

\begin{figure*}[htbp]
\centering
\includegraphics[width=\textwidth]{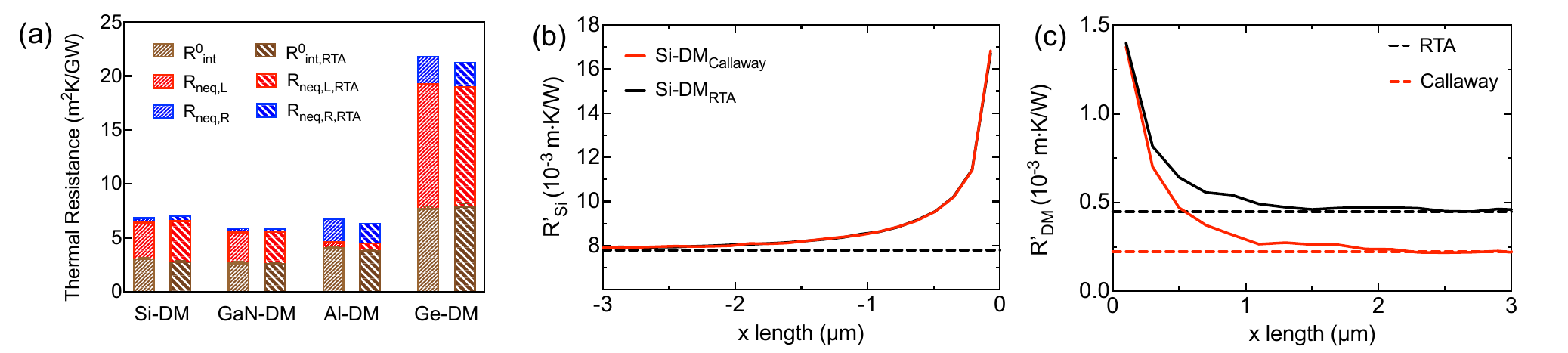}
\caption{Effect of the momentum-conserving nature of N-scattering on interfacial thermal transport. (a)~$R_{\mathrm{int}}$ and its components for all heterostructures obtained with the Callaway model (left bars) and the RTA (right bars). (b,c)~Local thermal resistivity $R'$ in (b)~Si and (c)~diamond for the Si--DM heterostructure obtained with the Callaway model (red) and the RTA (black) for phonon scattering in diamond. Dashed lines denote the bulk resistivity for each model.}
\label{fig:Callaway_vs_RTA}
\end{figure*}

The ultrahigh bulk thermal conductivity of diamond arises in part from the dominance of momentum-conserving N-scattering over U-scattering among its phonon--phonon scattering processes. U-scattering does not conserve the total crystal momentum and relaxes phonons toward the stationary Bose--Einstein distribution $f^{0}$, whereas N-scattering conserves the $x$ component of crystal momentum and relaxes phonons toward the displaced Bose--Einstein distribution $f^{\mathrm{disp}}$. In bulk under a uniform temperature gradient, N-scattering still contributes to the thermal resistivity, but its contribution is much smaller than that of U-scattering. Near an interface, both processes relax the interface-induced non-equilibrium toward the bulk distribution. This raises the question of whether the momentum-conserving nature of N-scattering also leads to a smaller non-equilibrium resistivity near the interface.

\begin{figure*}[htbp]
\centering
\includegraphics[width=\textwidth]{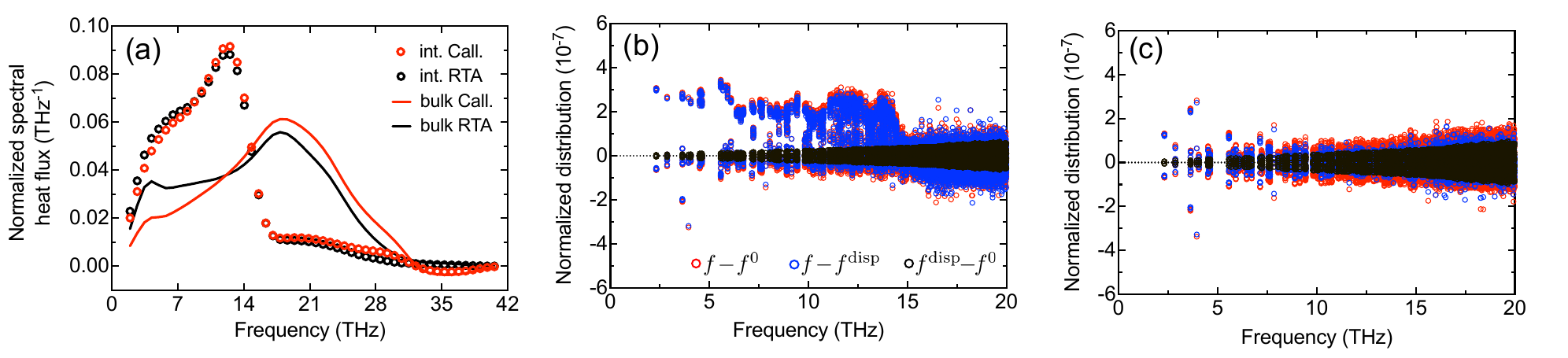}
\caption{Spectral analysis of phonon transport in diamond for the Si--DM heterostructure. (a)~Normalized spectral heat flux near the interface (int.) and far from the interface (bulk) obtained with the Callaway model (Call.) and the RTA. (b,c)~Deviations of the phonon distribution, $f-f^{0}$ (red), $f-f^{\mathrm{disp}}$ (blue), and $f^{\mathrm{disp}}-f^{0}$ (black), normalized by $f^{0}(f^{0}+1)$, (b)~near the interface ($x = 100$~nm) and (c)~far from the interface ($x = 7.9$~$\mu$m).}
\label{fig:spectral}
\end{figure*}

To address this question, we compare the thermal resistance and local resistivity obtained with the Callaway model, in which N-scattering relaxes phonons toward $f^{\mathrm{disp}}$, and with the relaxation time approximation (RTA), in which all scattering processes relax phonons toward $f^{0}$ (Fig.~\ref{fig:Callaway_vs_RTA}). As shown in Fig.~\ref{fig:Callaway_vs_RTA}(a), $R_{\mathrm{int}}$ obtained with the two models differs by less than 10\% for all heterostructures, with similar breakdowns into its components. Figures~\ref{fig:Callaway_vs_RTA}(b) and \ref{fig:Callaway_vs_RTA}(c) show the local thermal resistivity for the Si--DM heterostructure as an example. $R'_{\mathrm{Si}}$ is virtually identical for the two models. $R'_{\mathrm{DM}}$ differs far from the interface, where it approaches the bulk resistivity of each model; the two bulk resistivities differ by approximately a factor of two because the RTA does not consider the momentum-conserving nature of N-scattering. Near the interface, however, the two $R'_{\mathrm{DM}}$ profiles converge. The momentum-conserving nature of N-scattering therefore has little effect on the local thermal resistivity close to the interface.

We attribute this to the strong phonon non-equilibrium induced at the interface, which masks the influence of momentum conservation in N-scattering. Figure~\ref{fig:spectral}(a) compares the spectral heat flux in diamond near and far from the interface for the two models. Far from the interface, the two models yield noticeably different spectral heat fluxes, particularly below 14~THz. Near the interface, however, the spectral heat flux deviates from its bulk counterpart far more than the two models differ from each other. Whereas the heat far from the interface is carried by a broad spectrum of phonons extending up to approximately 30~THz, most of the heat near the interface is carried by phonons below approximately 16~THz, the maximum phonon frequency of Si, because interface scattering is elastic.

Figures~\ref{fig:spectral}(b) and \ref{fig:spectral}(c) further illustrate the strong phonon non-equilibrium near the interface. They compare $f-f^{0}$, $f-f^{\mathrm{disp}}$, and $f^{\mathrm{disp}}-f^{0}$, each normalized by $f^{0}(f^{0}+1)$, near and far from the interface corresponding to $x=100$~nm and $x=7.9$~$\mu$m, respectively. The first two quantities represent the deviations of the phonon distribution from the local equilibrium distributions toward which U- and N-scattering relax phonons, respectively. The third is the difference between these two local equilibrium distributions. Since $f-f^{0} = (f-f^{\mathrm{disp}}) + (f^{\mathrm{disp}}-f^{0})$, the two models yield noticeably different resistivities only when $f^{\mathrm{disp}}-f^{0}$ is significant compared with $f-f^{0}$ and $f-f^{\mathrm{disp}}$. Far from the interface [Fig.~\ref{fig:spectral}(c)], $f^{\mathrm{disp}}-f^{0}$ is comparable in magnitude to the deviations themselves. As a result, $f-f^{0}$ and $f-f^{\mathrm{disp}}$ differ noticeably, leading to different bulk resistivities for the two models. Near the interface [Fig.~\ref{fig:spectral}(b)], in contrast, $f-f^{0}$ and $f-f^{\mathrm{disp}}$ are much larger, particularly below 15~THz, whereas $f^{\mathrm{disp}}-f^{0}$ remains comparable to its bulk value. Consequently, $f-f^{0}$ and $f-f^{\mathrm{disp}}$ nearly coincide, and the momentum-conserving nature of N-scattering has a negligible effect on the local resistivity near the interface.

\section{Conclusion}

In summary, we have shown that diamond-based interfaces exhibit significant phonon non-equilibrium, distinguished from other interface families by the exceptionally high Debye temperature of diamond. By solving the PBE with the Callaway model using a kinetic MC method, we find that the non-equilibrium thermal resistance accounts for approximately 50\% of the total interfacial resistance at the Si--diamond and GaN--diamond interfaces. Its role becomes even more pronounced in high-mismatch systems. It accounts for approximately 65\% of the total resistance at the Ge--diamond interface, and at the Al--diamond interface it is concentrated in the diamond lead because the carrier non-equilibrium in Al relaxes within approximately 20~nm. Compared with other interface families, the diamond interfaces extend the correlation between the dimensionless non-equilibrium resistance and the Debye temperature ratio to much larger ratios, with the Ge--diamond and Al--diamond interfaces exhibiting the largest values among all interfaces considered. Despite the superior bulk thermal conductivity of diamond, replacing Si with diamond as the opposite lead increases the non-equilibrium thermal resistance of Si and GaN by the factors of
approximately 4 and 3, respectively, and raises their local thermal resistivity adjacent to the interface by more than 60\%. Because this additional resistivity is concentrated within approximately 500~nm of the interface, it can impede heat removal from hot spots in thin channel layers. Furthermore, the interface drives the phonon distribution so far from equilibrium that it masks the influence of momentum-conserving N-scattering. Consequently, the interfacial thermal resistances obtained with the Callaway model and the RTA differ by less than 10\%. These results establish a physical picture in which interfacial non-equilibrium overrides bulk phonon dynamics in diamond heterostructures, with direct implications for the thermal design of diamond-integrated high-power electronic devices.

\bibliography{references_updated}

\end{document}